\documentclass[sigconf,natbib=true]{acmart}

\usepackage{textcomp}
\usepackage{stfloats}
\usepackage{graphicx}
\usepackage{url}
\usepackage{verbatim}
\usepackage{amsmath}
\usepackage{amsthm}
\usepackage{booktabs}
\usepackage{multirow}
\usepackage{enumitem}
\usepackage{color, colortbl}

\definecolor{Gray}{rgb}{0.9, 0.9, 0.9}

\newtheorem{theorem}{Theorem}
\newtheorem{proposition}{Proposition}

\usepackage[ruled,linesnumbered]{algorithm2e}

\copyrightyear{2027}
\acmYear{2027}
\setcopyright{cc}
\setcctype{by}
\acmConference[KDD '27]{Proceedings of the 33rd ACM SIGKDD Conference on Knowledge Discovery and Data Mining V.1}{August 01--05, 2027}{San Jose, CA, USA}
\acmBooktitle{Proceedings of the 33rd ACM SIGKDD Conference on Knowledge Discovery and Data Mining V.1 (KDD '27), August 01--05, 2027, San Jose, CA, USA}
\acmDOI{10.1145/3862868.3871300}
\acmISBN{979-8-4007-3134-1/2027/08}

\begin{document}

\title[SCOPE]{Semantic IDs Are Interfaces: Stability-Constrained Evolution for Continual Generative Recommendation}

\author{Jinfeng Xu}
\email{jinfeng.xu@ubc.ca}
\authornote{Corresponding author.}
\affiliation{%
  \institution{The University of British Columbia}
  \city{Vancouver}
  \country{Canada}}

\author{Zheyu Chen}
\email{zyueee.chen@connect.polyu.hk}
\affiliation{%
  \institution{The Hong Kong Polytechnic University}
  \city{Hong Kong}
  \country{Hong Kong}}

\author{Ziyue Peng}
\email{zpengbe@connect.ust.hk}
\affiliation{%
    \institution{The Hong Kong University of Science and Technology
}  
  \city{Hong Kong}
  \country{Hong Kong}}
 
\author{Shuo Yang}
\email{shuoyang.ee@gmail.com}
\affiliation{%
  \institution{The University of Hong Kong}
  \city{HongKong SAR}
  \country{China}}

\author{Jinze Li}
\email{lijinze-hku@connect.hku.hk}
\affiliation{%
  \institution{The University of Hong Kong}
  \city{HongKong SAR}
  \country{China}}

\author{Jian Chen}
\email{ccccccj03@connect.hku.hk}
\affiliation{%
  {\institution{The University of Hong Kong}}
  \city{Hong Kong}
  \country{Hong Kong}}

\author{Wenhao Yuan}
\email{wenhao.yuan@connect.hku.hk}
\affiliation{%
  {\institution{The University of Hong Kong}}
  \city{Hong Kong}
  \country{Hong Kong}}

\author{Shujie Li}
\email{u3012850@connect.hku.hk}
\affiliation{%
  {\institution{The University of Hong Kong}}
  \city{Hong Kong}
  \country{Hong Kong}}

\author{Victor Leung}
\authornotemark[1]
\email{vleung@computer.org}
\affiliation{%
  \institution{The University of British Columbia
}
  \city{Vancouver}
  \country{Canada}}

\renewcommand{\shortauthors}{Jinfeng Xu et al.}

 
\begin{abstract}
Generative recommender models represent items as discrete semantic IDs and generate recommendation lists as token sequences. This design makes item identifiers more than bookkeeping devices: they become the model-facing interface between a dynamic catalog and an autoregressive recommender. In continual environments, refreshing semantic IDs can improve adaptation to newly observed interactions, but it can also migrate the token targets of old and frequent items. Such migration perturbs historical sequences, weakens previously learned token-embedding alignment, and can waste substantial computation without proportional ranking gains. This paper studies \emph{stability-constrained semantic ID evolution}, a continual recommendation problem that jointly optimizes ranking utility and interface migration cost. We first show that unconstrained semantic-ID evolution can create high support-weighted and head-item code churn, revealing a mismatch between code adaptivity and serving stability. We then propose SCOPE, a deployment-layer method that treats updated codes as candidates and selects only the migrations expected to improve recommendation while satisfying explicit stability constraints. SCOPE supports lightweight drift-based utilities and teacher-rank-aligned utilities, and admits budgeted selection with interpretable migration controls. On continual Amazon recommendation benchmarks, SCOPE improves H@10 and N@10 over full migration across the evaluated dataset-period comparisons, while reducing support-weighted churn by up to 82.7\%, test-sequence position perturbation by 57.2\%, and consistently suppressing migrations among high-support head items. These results suggest that continual generative recommendation should evaluate not only how well semantic IDs adapt, but also how reliably their token interface evolves.
\end{abstract}



\maketitle

\section{Introduction}
\label{sec:introduction}

Generative recommendation is becoming a central paradigm for sequential recommendation, where the next item is produced by autoregressively generating a sequence of tokens rather than scoring a fixed item table~\cite{geng2022p5,rajput2023tiger,wang2023generative,li2024generative_survey}. A key design behind this paradigm is the replacement of atomic item IDs with \emph{semantic IDs}: short discrete code sequences obtained from content, collaborative signals, or learned tokenizers~\cite{hua2023index,wang2024letter,zheng2024lcrec,liu2025etegrec}. These semantic IDs are attractive because they compress a large item space, encode item relatedness, and allow autoregressive models to share statistical strength across similar items. As a result, identifier design has moved from a preprocessing detail to a core modeling component of generative recommendation.

However, semantic IDs also introduce a rarely examined systems-level consequence. Once a generative recommender is trained, an item's semantic ID is no longer a private representation inside the tokenizer; it becomes a \emph{model-facing interface}. It determines the token targets in user histories, the learned token embeddings in the recommender, and the generated outputs used for retrieval. In dynamic recommendation environments, item catalogs and user-item interactions evolve continuously~\cite{chen2023continual_retrieval,wu2021lifelong,shi2024lsat}. Continual tokenizers therefore need to adapt identifiers to new items and changing collaborative semantics~\cite{feng2026dact}. Yet changing an old item's ID also changes the supervision interface already learned by the recommender, so a beneficial representation update can become a disruptive target-token migration.

This interface perspective reveals a limitation in how continual generative recommendation is commonly evaluated. Existing work mainly asks whether updated identifiers improve ranking accuracy or reduce average code changes~\cite{feng2026dact}. But not all code changes are equally disruptive. Migrating a rare item may affect few training positions, whereas migrating a head item can rewrite a large portion of user histories and invalidate high-support token embeddings. Similarly, two methods with the same number of changed items can have different serving consequences depending on whether their changes concentrate on frequent items, cold items, or sequence-critical positions. Therefore, the central question is not simply \emph{how many semantic IDs should change}, but \emph{which identifier migrations should be deployed under an explicit interface-stability budget}.

Consider a seasonal shift in which the collaborative context of a popular item changes. A continual tokenizer may assign a new code that better matches recent co-occurrence patterns. From the tokenizer's perspective, this is a reasonable adaptation; from the recommender's perspective, the same decision rewrites many historical target tokens if the item is frequent. Freezing all old identifiers avoids this disruption but fails to track genuine semantic drift. Continual generative recommendation therefore faces a deployment-level stability-plasticity tradeoff that is distinct from classical parameter forgetting~\cite{kirkpatrick2017ewc,shin2017deep,wang2024continual_survey}: the object being stabilized is the discrete item-token interface between an evolving catalog and an autoregressive recommender.

In this paper, we formulate \emph{stability-constrained semantic ID evolution}. Given candidate codes produced by a continual tokenizer, the task is to select the old-item migrations that are expected to improve recommendation while satisfying explicit constraints on interface disruption. This formulation separates two decisions that are often coupled: discovering candidate semantic evolution and deciding whether the evolution should be deployed. The first decision is handled by continual tokenization; the second requires utility-aware migration control. We define migration costs that reflect actual recommender exposure, including support-weighted churn, head-item churn, and sequence-level perturbation, and connect these costs to the expected fraction of rewritten token positions.

We instantiate this formulation with SCOPE, a stability-constrained code evolution framework. SCOPE treats updated semantic IDs as candidates, scores each old-item migration by its expected recommendation utility, and selects a feasible migration set under budget, support, and head-item constraints. A lightweight variant uses code drift and item support, while the main variant estimates rank-aligned utility from validation behavior, favoring migrations that improve top-$K$ recommendation rather than merely move in token space. This design does not equate stability with changing fewer items. Randomly dropping migrations can reduce churn but has no reason to preserve ranking quality. SCOPE instead treats migration as a utility-cost decision and optimizes the frontier between accuracy and interface stability.

We evaluate this formulation on continual Amazon recommendation benchmarks with standard generative-retrieval backbones and chronological update periods. The results reveal a deployment gap that is not visible from ranking metrics alone: on the Tools transition, unconstrained semantic-ID evolution induces 28.6\% support-weighted churn, 29.6\% head-item churn, and 25.3\% average test-sequence perturbation. SCOPE improves over full migration in all twelve dataset-period comparisons on H@10 and N@10, with average relative gains of 4.33\% and 5.74\%, respectively. At the same time, it reduces support-weighted churn by up to 82.7\% and test-sequence perturbation by 57.2\%, while consistently suppressing migrations among high-support head items. More importantly, migration-controlled counterfactuals show that the gain is not explained by changing fewer items: random-budget migration hurts ranking, and support-only migration lacks rank-aligned selection. These results suggest that future continual generative recommenders should report not only ranking accuracy, but also the stability cost of deploying evolving semantic IDs. The contributions are summarized as follows:
\begin{itemize}[leftmargin=*]
    \item We introduce the perspective that semantic IDs are model-facing interfaces in generative recommendation, and identify old-item ID migration as a distinct deployment risk in continual settings.
    \item We formulate stability-constrained semantic ID evolution, defining support-weighted, head-item, and sequence-level migration costs that capture how identifier changes perturb the downstream recommender.
    \item We propose SCOPE, a utility-aware migration-selection framework that combines rank-aligned migration utility with explicit interface-stability constraints.
    \item We provide theoretical analysis linking support-weighted churn to interface-induced loss perturbation, and empirical evidence that SCOPE improves the frontier between accuracy and interface stability over full migration, random-budget migration, support-only migration, and drift-only migration.
\end{itemize}

\section{Related Work}
\label{sec:related_work}

\textbf{Sequential and generative recommendation.}
Sequential recommendation models user histories as ordered interaction sequences. Early neural approaches such as GRU4Rec~\cite{hidasi2015gru4rec} and SASRec~\cite{kang2018sasrec} established recurrent and self-attentive modeling as strong backbones, while graph-based collaborative filtering models such as LightGCN~\cite{he2020lightgcn} remain important sources of collaborative item representations. Recently, generative recommendation has reformulated retrieval and ranking as sequence generation. P5~\cite{geng2022p5} casts multiple recommendation tasks into a unified language-processing paradigm, and broader surveys articulate generative recommendation as a next-generation recommender paradigm~\cite{wang2023generative,li2024generative_survey}. TIGER~\cite{rajput2023tiger} further shows that items can be represented as semantic ID sequences and generated autoregressively, making identifier design a central modeling choice. Our work follows this generative-ID setting but focuses on what happens when those identifiers evolve across time.

\textbf{Item identifiers and semantic tokenization.}
A growing body of work studies how items should be indexed for generative recommendation. Hua et al.~\cite{hua2023index} systematically compare item-ID indexing strategies for recommendation foundation models. LC-Rec~\cite{zheng2024lcrec} adapts large language models by integrating collaborative semantics into item indices. TIGER~\cite{rajput2023tiger} uses residual vector quantization~\cite{oord2017vqvae} to create short semantic IDs, while LETTER~\cite{wang2024letter} learns item tokenization with hierarchical semantic regularization, collaborative alignment, and assignment diversity, building on the broader representation-learning principle that useful discrete codes should preserve task-relevant structure~\cite{bengio2013representation}. End-to-end tokenization methods~\cite{liu2025etegrec} couple tokenizer learning with the generative recommender, and transferable tokenization methods such as UTGRec~\cite{zheng2025utgrec} study cross-domain generalization. Other recent systems integrate content and collaborative signals through two-stream generation~\cite{wang2024eager}, content-based collaborative generation~\cite{wang2024colarec}, prototypical contrastive learning~\cite{xiao2025unger}, and LLM-oriented tokenization~\cite{qu2025tokenrec}. These methods improve the quality of static or stage-local identifiers. SCOPE addresses a complementary deployment question: once a continual tokenizer proposes new identifiers, which old-item migrations should be exposed to the recommender interface?

Recent recommendation representations also strengthen robustness~\cite{xu2025enhancing}, introduce cost-free virtual interactions~\cite{xu2026vi}, share a high-quality item graph across multimodal objectives~\cite{xu2026one}, and improve user initialization without extra training~\cite{xu2026well}. Complementary advances model multimodal sequences with category-guided experts~\cite{xu2026cammsr} and collaborative structure through group variational inference or curvature-aware propagation~\cite{xu2026dggvae,xu2026neural}. These approaches improve model representations; SCOPE governs how an evolved discrete representation is deployed as an autoregressive interface.

\textbf{Continual tokenization for generative recommendation.}
Continual tokenization is motivated by two forms of non-stationarity: new items require fresh identifiers, and new interactions can change the collaborative meaning of old items. Drift-aware tokenization adapts identifiers through fine-tuning or reassignment~\cite{feng2026dact}. Baikalov et al.~\cite{baikalov2026mitigating} globally align refreshed collaborative SIDs with an existing vocabulary to preserve checkpoint compatibility, while Zheng et al.~\cite{zheng2025stability} redesign SID parameterization through semantic prefix n-grams to stabilize high-cardinality embeddings. SCOPE instead introduces a post-generation decision variable: for each old item, retain its deployed SID or adopt its candidate. The resulting mixed codebook is optimized for downstream rank utility under traffic-weighted exposure budgets.

\textbf{Continual recommendation and stability-plasticity.}
Continual learning studies how models adapt to new data while retaining useful prior knowledge~\cite{kirkpatrick2017ewc,shin2017deep,wang2024continual_survey}. In recommendation, dynamic corpora and evolving user interests make this problem operationally important. Continual generative retrieval~\cite{chen2023continual_retrieval} and incremental multi-interest attention~\cite{wu2021lifelong} emphasize that temporal evolution cannot be handled by static training alone. LLM-based recommender updates have also been studied through dual-LoRA short/long-term adaptation~\cite{shi2024lsat} and proximal LoRA regularization~\cite{yoo2025peso}. These methods mainly control model parameters or adapters. In contrast, SCOPE controls the item-token interface itself, which is uniquely important for generative recommenders whose supervision targets are identifier tokens.

\textbf{Interface stability and constrained deployment.}
Existing continual recommendation work often reports ranking quality, training time, and forgetting, but semantic-ID migration introduces an additional deployment-level quantity: how much of the previously learned item-token interface is rewritten. This concern is related to constrained learning and budgeted subset selection, where a system maximizes utility under resource or risk constraints. Our formulation specializes this idea to semantic IDs by defining migration costs that reflect recommender traffic and training exposure. In doing so, SCOPE changes the question from ``can the tokenizer adapt?'' to ``which adaptations should be deployed under an explicit interface-stability budget?''
Value-aware allocation has also been studied for recommendation agents, where a limited reflection budget is assigned to users expected to benefit from it~\cite{xu2026reflection}. SCOPE applies budgeted selection to a distinct action---old-item SID migration---and couples it with interface-exposure constraints.

\section{Investigation}
\label{sec:investigation}

We begin by examining what full semantic-ID adaptation changes in a continual generative recommender. Let $c_i^{t}$ denote the semantic code of item $i$ before an update and $\tilde{c}_i^{t+1}$ denote the candidate code proposed for the next period. A full candidate deployment replaces $c_i^t$ by $\tilde{c}_i^{t+1}$ for every migrated old item. Ranking objective evaluates whether this replacement improves recommendation, but it does not measure how much of the learned token interface is rewritten.

\subsection{Migration Costs}

We evaluate four forms of migration cost. First, \emph{item churn} measures the fraction of old items whose code changes:
\begin{equation}
    C_{\mathrm{item}}=\frac{1}{|\mathcal{I}_{old}|}\sum_{i\in\mathcal{I}_{old}}\mathbf{1}[c_i^{t}\neq c_i^{t+1}].
\end{equation}

Second, \emph{token churn} measures the fraction of code positions changed across old items. Third, \emph{support-weighted churn} weights item changes by empirical item frequency $p_i$:
\begin{equation}
    C_{\mathrm{sup}}=\sum_{i\in\mathcal{I}_{old}} p_i\mathbf{1}[c_i^{t}\neq c_i^{t+1}].
\end{equation}

Finally, \emph{sequence perturbation} computes the expected fraction of item positions in evaluation histories whose target token sequence changes after migration. This metric is closest to the training and serving interface seen by the generative recommender.

\subsection{Empirical Finding}

Table~\ref{tab:migration_costs} reports migration costs on the Tools continual transition using the strongest full-migration tokenizer available in our benchmark. Full deployment updates 23.6\% of old items and changes 17.2\% of old-item code tokens. More importantly, these updates are not concentrated only in rare items: support-weighted churn reaches 28.6\%, head-5\% churn reaches 29.6\%, and an average test sequence has 25.3\% of its item positions affected. Therefore, full semantic-ID adaptation can substantially rewrite the downstream generative interface.

\begin{table}[!t]
\centering
\caption{Interface migration of full and budgeted migration policies on the Tools continual transition.}
 \vskip -0.1in
\label{tab:migration_costs}
\small
\setlength{\tabcolsep}{3.5pt}
\begin{tabular}{lccccc}
\toprule
Method & Item & Token & Support & Seq. & Head \\
\midrule
DACT & 0.236 & 0.172 & 0.286 & 0.253 & 0.296 \\
Drift-high & 0.200 & 0.150 & 0.245 & 0.216 & 0.228 \\
Random-budget & 0.200 & 0.146 & 0.240 & 0.215 & 0.207 \\
Support-low & 0.200 & 0.145 & 0.118 & 0.167 & 0.044 \\
\bottomrule
\end{tabular}
 \vskip -0.1in
\end{table}

This observation also clarifies why ``updating fewer items'' is an insufficient contribution. Random budgeted migration reduces item and token churn, but it yields poor ranking performance and still changes many high-support tokens. Support-low migration better protects frequent items, but it ignores which code updates are ranking-useful. A strong method should simultaneously reason about utility and interface cost.

\section{Methodology}
\label{sec:methodology}

\subsection{Overview}

\begin{figure*}[!t]
    \centering
    \includegraphics[width=\textwidth]{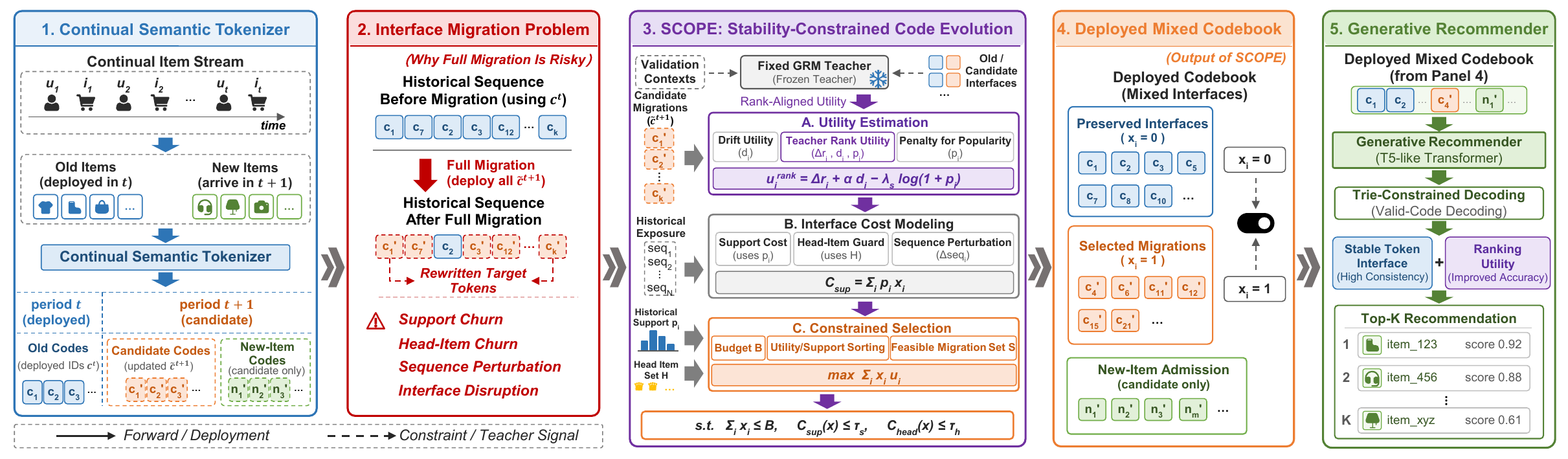}
     \vskip -0.1in
    \caption{SCOPE separates candidate SID generation from stability-constrained deployment. Rank utility and exposure constraints gate old-item migrations.}
     \vskip -0.1in
    \label{fig:scope_overview}
\end{figure*}

SCOPE\footnote{Code can be found at: \href{https://anonymous.4open.science/r/SCOPE-anon}{https://anonymous.4open.science/r/SCOPE-anon}.} operates after a continual semantic tokenizer has produced candidate codes for the next period. Rather than changing the tokenizer itself, SCOPE controls which old-item code changes are deployed to the generative recommender. This design keeps semantic discovery and interface deployment as separate decisions: the tokenizer proposes how item semantics may evolve, while SCOPE decides which proposals should be exposed as new target tokens. The overall architecture is shown in Figure~\ref{fig:scope_overview}. 

Let $\mathcal{I}_{old}$ be the old item set and $\mathcal{I}_{new}$ be newly arrived items. New items have no previous interface and are always assigned the candidate code. For each old item $i\in\mathcal{I}_{old}$, let $c_i^t=(c_{i,1}^t,\ldots,c_{i,L}^t)$ denote its deployed semantic ID at period $t$, and let $\tilde{c}_i^{t+1}$ denote the candidate code produced for period $t+1$. SCOPE introduces a binary migration variable $x_i\in\{0,1\}$:
\begin{equation}
    c_i^{t+1}(x_i)=
    \begin{cases}
    \tilde{c}_i^{t+1}, & x_i=1,\\
    c_i^t, & x_i=0.
    \end{cases}
\end{equation}

The deployed codebook is therefore a mixture of preserved interfaces and selected semantic updates. New items are always admitted because they have no previous code, while old items are migrated only when the expected ranking gain justifies the interface cost.

\subsection{Stability-Constrained Evolution Objective}

The central optimization problem is to deploy useful semantic evolution without rewriting too much of the learned token interface. We write:
\begin{equation}
\max_{\mathbf{x}\in\{0,1\}^{|\mathcal{I}_{old}|}} \sum_{i\in\mathcal{I}_{old}} x_i u_i
\quad
\mathrm{s.t.}\quad
\sum_i x_i \le B,\;
C_{\mathrm{sup}}(\mathbf{x})\le \tau_s,\;
C_{\mathrm{head}}(\mathbf{x})\le \tau_h,
\label{eq:scope_objective}
\end{equation}
where $u_i$ estimates the recommendation utility of migrating item $i$, $B$ is an item-level migration budget, $\tau_s$ bounds support-weighted churn, and $\tau_h$ bounds migration among the most frequent items. The support cost is:
\begin{equation}
    C_{\mathrm{sup}}(\mathbf{x})=\sum_{i\in\mathcal{I}_{old}} p_i x_i\mathbf{1}[c_i^t\neq \tilde{c}_i^{t+1}],
\end{equation}
where $p_i$ is the empirical frequency of item $i$ in historical sequences. The complementary head cost targets the highest-traffic subset.
For transition $t\!\rightarrow\!t+1$, both $p_i$ and the head set $\mathcal{H}_t$ are computed from cumulative training interactions through period $t$; validation and test interactions are excluded. We set $|\mathcal{H}_t|=\operatorname{round}(0.05|\mathcal{I}_{old}^t|)$ and define
\begin{equation}
 C_{\mathrm{head}}(\mathbf{x})=\frac{1}{|\mathcal{H}_t|}\sum_{i\in\mathcal{H}_t}x_i\mathbf{1}[c_i^t\neq\tilde c_i^{t+1}].
\end{equation}
The set is recomputed at every transition, allowing the guard to follow changes in traffic rather than permanently freezing the same items.

We also report sequence perturbation as an evaluation metric. For an evaluation history set $\mathcal{S}$, let $\mathcal{P}(s)$ denote the item positions in sequence $s$. We compute:
\begin{equation}
    C_{\mathrm{seq}}(\mathbf{x})=
    \frac{1}{|\mathcal{S}|}\sum_{s\in\mathcal{S}}
    \frac{1}{|\mathcal{P}(s)|}\sum_{i\in\mathcal{P}(s)}
    x_i\mathbf{1}[c_i^t\neq \tilde{c}_i^{t+1}].
\end{equation}

Repeated item occurrences are counted because they correspond to repeated supervision or serving exposure. New items are excluded from old-item migration costs, since they have no previous interface to preserve.

Unlike conventional continual-learning objectives that regularize model parameters or tokenizer embeddings, Eq.~\ref{eq:scope_objective} constrains the interface seen by the autoregressive recommender. High-support items are charged more heavily because their migration rewrites more training positions and affects more serving contexts.

\subsection{Migration Utility}

The selector requires a utility score for each candidate migration. SCOPE supports two estimators with different cost-accuracy tradeoffs. The lightweight estimator uses code displacement:
\begin{equation}
u_i^{\mathrm{drift}} =
d(c_i^t,\tilde{c}_i^{t+1})-\lambda_s\log(1+p_i),
\end{equation}
where $d(\cdot,\cdot)$ is normalized Hamming distance over code positions. This variant is cheap and useful when large code movement indicates meaningful collaborative drift. However, semantic movement alone is not necessarily ranking-useful.

The main variant uses a rank-aligned utility. The teacher is the generative recommender checkpoint from the current period before migration selection. For each candidate item $i$, we evaluate the same validation contexts twice with fixed recommender parameters: once using the deployed code $c_i^t$ and once using the candidate code $\tilde{c}_i^{t+1}$, while leaving all other item codes unchanged. This produces an interface-local estimate of whether migrating $i$ improves the teacher's ranking behavior without retraining the recommender for every candidate. Let $\mathcal{V}_i$ be validation contexts in which item $i$ appears as the target or as a competitive candidate. Let $r_i^{old}(v)$ and $r_i^{new}(v)$ denote the teacher rank of item $i$ under the old and candidate code interfaces for validation context $v$. We define
\begin{equation}
    \Delta r_i=\frac{1}{|\mathcal{V}_i|}\sum_{v\in\mathcal{V}_i}
    \left[\phi(r_i^{new}(v))-\phi(r_i^{old}(v))\right],
    \label{eq:rank_utility}
\end{equation}
where $\phi(r)=1/\log_2(1+r)$ maps rank improvements to positive top-rank utility (e.g., rank $10\!\rightarrow\!1$ gives $1-1/\log_2(11)=0.7109$). The main score is:
\begin{equation}
u_i^{\mathrm{rank}} =
\Delta r_i+\alpha d(c_i^t,\tilde{c}_i^{t+1})
-\lambda_s\log(1+p_i).
\label{eq:utility}
\end{equation}

The first term rewards migrations that improve top-rank behavior, the second term preserves sensitivity to semantic drift, and the third term discourages unnecessary high-support rewrites.

For scalability, teacher ranks are computed on a validation shortlist rather than the full catalog. We use the ground-truth item, sampled negatives, and high-score candidates from the current recommender, which matches the standard sampled evaluation protocol used during validation. The teacher-rank computation is performed once per continual transition and only affects the migration gate; the final recommender is then trained or fine-tuned with the selected codebook.

\subsection{Selection and Deployment}

The constrained subset-selection problem in Eq.~\ref{eq:scope_objective} can be solved by knapsack-style dynamic programming after discretizing support, but a deterministic greedy rule is sufficient and easier to audit in continual deployment. SCOPE ranks changed candidates by utility-to-support ratio, skips non-positive-utility migrations, and admits an item only if the resulting set satisfies the item, support, and head constraints. The resulting selector exposes the marginal utility--cost tradeoff and avoids treating migration count as the only notion of stability.

\begin{algorithm}[!t]
\caption{SCOPE Semantic-ID Evolution}
\label{alg:scope}
\KwIn{Old codes $c^t$, candidates $\tilde{c}^{t+1}$, support $p$, head set $\mathcal H_t$, budget $B$, constraints $\tau_s,\tau_h$}
\KwOut{Deployed codes $c^{t+1}$}
Compute candidate migration costs $g_i=\mathbf{1}[c_i^t\neq\tilde{c}_i^{t+1}]$\;
Estimate utility $u_i$ by drift or teacher-rank alignment\;
Keep changed candidates $\mathcal{C}=\{i:g_i=1\}$ and sort them by $u_i/(p_i+\epsilon)$\;
Initialize $S\leftarrow\emptyset$\;
\For{$i\in\mathcal{C}$ in sorted order}{
  \If{$u_i\le 0$}{\textbf{continue}\;}
  \If{$|S\cup\{i\}|\le B$, $C_{\mathrm{sup}}(S\cup\{i\})\le\tau_s$, and $C_{\mathrm{head}}(S\cup\{i\})\le\tau_h$}{
    $S\leftarrow S\cup\{i\}$\;
  }
}
Set $c_i^{t+1}=\tilde{c}_i^{t+1}$ for $i\in S$ and $c_i^{t+1}=c_i^t$ otherwise\;
\end{algorithm}

\subsection{Theoretical Analysis}

We use theory to justify why the migration constraints are tied to recommender-facing quantities rather than to an arbitrary count of changed IDs. Proofs are deferred to Appendix~\ref{app:proofs}.

\begin{theorem}[Interface perturbation bound]
\label{thm:interface_bound}
Let $q_i$ be the item distribution over positions in evaluation sequences after chronological preprocessing, and define:
\begin{equation}
    \Delta_{\mathrm{seq}}(\mathbf{x})=
    \sum_{i\in\mathcal{I}_{old}} q_i x_i\mathbf{1}[c_i^t\neq \tilde{c}_i^{t+1}].
\end{equation}

For a history $h$ containing $T$ item positions, let $\bar\ell_k(h)$ aggregate the semantic-ID token losses associated with item position $k$. Assume that replacing one item ID affects at most $H$ subsequent item-position losses and changes each by at most $\rho$, uniformly over the intermediate histories produced by sequential replacements. If $m$ positions are rewritten, define $\Delta_{\mathrm{seq}}(h)=m/T$ and let $\Delta L_{\mathrm{seq}}(h)$ be the per-item-position average absolute loss change. Then
\begin{equation}
    \Delta L_{\mathrm{seq}}(h)\le H\rho\,\Delta_{\mathrm{seq}}(h).
\end{equation}
Averaging over evaluation histories yields
\begin{equation}
    \Delta L_{\mathrm{seq}}(\mathbf{x})
    \le H\rho\,\Delta_{\mathrm{seq}}(\mathbf{x})
    \le H\rho\left(C_{\mathrm{sup}}(\mathbf{x})+\|q-p\|_1\right).
\end{equation}
\end{theorem}

Theorem~\ref{thm:interface_bound} formalizes why support-weighted churn is a meaningful deployment metric. When historical support $p$ approximates sequence-position exposure $q$, bounding $C_{\mathrm{sup}}$ controls sequence-average interface perturbation up to the influence horizon $H$.

\begin{proposition}[Utility robustness under estimation error]
\label{prop:utility_robustness}
Let $u_i^\star$ be the true migration utility and $\hat{u}_i$ be an estimate satisfying $|\hat{u}_i-u_i^\star|\le \epsilon$ for all items. Suppose a selector returns a feasible set $\hat{S}$ whose estimated utility is at least a $\gamma$ fraction of the optimal feasible estimated utility, where $0<\gamma\le1$. Let $S^\star$ be the optimal feasible set under true utility and assume $|S^\star|,|\hat{S}|\le B$. Then
\begin{equation}
\sum_{i\in\hat{S}}u_i^\star
\ge
\gamma\sum_{i\in S^\star}u_i^\star-(1+\gamma)\epsilon B.
\end{equation}
\end{proposition}

Proposition~\ref{prop:utility_robustness} clarifies the role of teacher-rank-aligned utility. Under the same stability constraints, a utility estimate that better matches top-$K$ behavior narrows the gap to the best feasible migration set. Random or support-only selectors can reduce churn but have no comparable utility rationale.

\section{Evaluation}
\label{sec:evaluation}

\subsection{Experimental Setup}

\textbf{Evaluation questions.}
Our experiments ask whether stability-constrained ID evolution improves ranking; whether its gains come from utility-aware migration rather than simply changing fewer IDs; which constraints shape the accuracy--churn frontier; whether the selector generalizes across candidate generators and recommenders; and whether its utility and churn measures track realized post-update behavior.

\textbf{Datasets and protocol.}
We evaluate on three Amazon review datasets, Beauty, Tools, and Toys, under the standard continual generative recommendation protocol used by TIGER-style semantic-ID recommenders~\cite{rajput2023tiger,feng2026dact}. The first 60\% of interactions form P0 for pre-training, and the remaining 40\% are evenly divided into four chronological update periods P1--P4. At each period, the model can access new interactions for training and is evaluated on the corresponding held-out next-item prediction split. Dataset statistics are summarized in Table~\ref{tab:datasets}. SCOPE operates after candidate semantic IDs have been produced: it decides which old-item migrations are exposed as recommender-facing targets while leaving the backbone recommender, candidate tokenizer, and chronological data split unchanged.

\begin{table}[!t]
\centering
\caption{Dataset statistics under continual updates.}
 \vskip -0.1in
\label{tab:datasets}
\small
\setlength{\tabcolsep}{5pt}
\begin{tabular}{lcccc}
\toprule
Dataset & \#Users & \#Items & \#Interactions & Sparsity \\
\midrule
Beauty & 22,363 & 12,101 & 198,502 & 99.927\% \\
Tools & 16,638 & 10,217 & 134,476 & 99.921\% \\
Toys & 19,412 & 11,924 & 167,597 & 99.928\% \\
\bottomrule
\end{tabular}
 \vskip -0.1in
\end{table}

\textbf{Backbone and baselines.}
All methods are evaluated with the TIGER generative retrieval backbone~\cite{rajput2023tiger}, so differences come from how the semantic-ID interface is updated rather than from changing the recommender architecture. We organize baselines into three groups. The first group contains static or partially updated TIGER variants: frozen tokenizer and recommender, tokenizer-only fine-tuning, recommender-only fine-tuning, joint fine-tuning, and tokenizer fine-tuning followed by recommender retraining. These baselines test whether continual recommendation can be solved by conventional parameter updates alone. The second group contains continual semantic-ID adaptation methods, including Reformer-style updating and a drift-aware continual tokenizer~\cite{feng2026dact}. This group represents full migration, where candidate codes for old items are deployed without an interface-stability decision. The third group contains matched-budget migration policies: Random-budget, Drift-high, and Support-low. They use the same candidate codebook and similar migration budgets as SCOPE, but replace rank-aligned utility with random selection, code-movement priority, or support preservation. This design makes the comparison diagnostic rather than leaderboard-oriented: it tests whether SCOPE learns a better deployment policy, not merely whether it deploys fewer codes.

\textbf{Metrics.}
For ranking evaluation, we report Hit Ratio and NDCG at $K\in\{5,10\}$, following prior generative recommendation work~\cite{rajput2023tiger,feng2026dact}. The main comparison reports the full metric set, while the stability and diagnostic studies use H@10/N@10 as the representative ranking view to keep the tradeoff tables readable. Interface stability is measured from complementary views: item churn counts migrated old items, token churn measures code-level rewriting, support-weighted churn weights migrations by training exposure, head-5\% churn focuses on high-traffic items, and sequence perturbation estimates how many positions in evaluation histories are rewritten after migration. Together, these metrics distinguish ranking quality from the operational cost of changing the learned item-token interface.

\textbf{Implementation and parameter selection.}
For fairness, SCOPE and all migration-policy counterfactuals start from the same candidate semantic IDs, use the same training/validation/test split, and retrain or evaluate the same TIGER recommender after deployment. We tune every baseline over the ranges recommended in its original paper under this shared validation protocol. All SCOPE hyperparameters are selected on validation data from the current continual transition: we tune $\alpha$ and $\lambda_s$ on small logarithmic grids, choose the migration budget $B$ from $\{10\%,15\%,20\%,25\%\}$ of migrated old items, and set $\tau_s$ to the validation support-churn level that maximizes N@10 under the budget. The head constraint uses the top 5\% most frequent old items unless otherwise stated. The same selection rule is used across datasets and periods, and no test labels are used for selecting migrations or hyperparameters. All experiments were conducted on a single NVIDIA RTX PRO 6000 GPU.

\textbf{Efficiency and diagnostic protocol.}
Teacher-rank utilities are computed once per transition on validation shortlists and are not used during final model inference, so SCOPE changes the deployment-time codebook rather than the online scoring procedure. We report relative selection time in Table~\ref{tab:deployment_diagnostics}, normalized by SCOPE-rank. To test whether the greedy constrained selector leaves substantial utility on the table, we compare with a discretized dynamic-programming upper bound on the same candidate set. We also include Lagrangian-select, a deployment-stage multi-objective alternative that scores each migration by utility minus support cost without enforcing the same explicit feasibility constraints.

\subsection{Overall Performance}

Table~\ref{tab:main_results} reports period-wise ranking results under TIGER backbone; patterns are consistent across datasets and continual periods.

\begin{table*}[!t]
\centering
\caption{TIGER performance under chronological updates. Bold/underlined denote best/second-best; $^{*}$ marks paired $p<.05$ versus the strongest baseline. DACT denotes full migration.}
\vskip -0.1in
\label{tab:main_results}
\scriptsize
\setlength{\tabcolsep}{2.3pt}
\renewcommand{\arraystretch}{1.07}
\resizebox{\textwidth}{!}{%
\begin{tabular}{ll@{\hspace{4pt}}cccccccccccccccc}
\toprule
\multirow{2}{*}{Dataset} & \multirow{2}{*}{Method}
& \multicolumn{4}{c}{Period 1} & \multicolumn{4}{c}{Period 2}
& \multicolumn{4}{c}{Period 3} & \multicolumn{4}{c}{Period 4} \\
\cmidrule(lr){3-6}\cmidrule(lr){7-10}\cmidrule(lr){11-14}\cmidrule(lr){15-18}
 & & H@5 & H@10 & N@5 & N@10 & H@5 & H@10 & N@5 & N@10
 & H@5 & H@10 & N@5 & N@10 & H@5 & H@10 & N@5 & N@10 \\
\midrule
\multirow{8}{*}{Beauty}
& Frozen Tok.+GRM & 0.0279 & 0.0443 & 0.0151 & 0.0192 & 0.0207 & 0.0341 & 0.0105 & 0.0139 & 0.0172 & 0.0268 & 0.0086 & 0.0111 & 0.0147 & 0.0223 & 0.0070 & 0.0089 \\
& FT Tok. only & 0.0065 & 0.0104 & 0.0035 & 0.0045 & 0.0049 & 0.0106 & 0.0020 & 0.0034 & 0.0026 & 0.0044 & 0.0011 & 0.0016 & 0.0041 & 0.0092 & 0.0019 & 0.0031 \\
& FT GRM only & 0.0274 & 0.0469 & 0.0162 & 0.0226 & 0.0211 & 0.0407 & 0.0128 & 0.0191 & 0.0293 & 0.0524 & 0.0185 & 0.0259 & 0.0336 & 0.0514 & 0.0207 & 0.0265 \\
& FT Tok.+GRM & 0.0270 & 0.0483 & 0.0169 & 0.0237 & 0.0218 & 0.0422 & 0.0129 & 0.0194 & 0.0328 & 0.0547 & 0.0200 & 0.0270 & 0.0316 & 0.0575 & 0.0205 & 0.0288 \\
& FT Tok.+RT GRM & 0.0253 & 0.0401 & 0.0156 & 0.0203 & 0.0208 & 0.0378 & 0.0125 & 0.0180 & 0.0392 & \underline{0.0628} & 0.0245 & \underline{0.0321} & 0.0321 & 0.0534 & 0.0198 & 0.0267 \\
& Reformer & 0.0285 & 0.0483 & 0.0171 & 0.0235 & 0.0246 & 0.0438 & 0.0153 & 0.0214 & 0.0328 & 0.0544 & 0.0212 & 0.0281 & 0.0285 & 0.0515 & 0.0189 & 0.0263 \\
& DACT & \underline{0.0299} & \underline{0.0531} & \underline{0.0191} & \underline{0.0266} & \underline{0.0267} & \underline{0.0465} & \underline{0.0167} & \underline{0.0230} & \underline{0.0398} & 0.0605 & \underline{0.0250} & 0.0316 & \underline{0.0368} & \underline{0.0609} & \underline{0.0228} & \underline{0.0305} \\
& SCOPE-rank & \textbf{0.0311}$^{*}$ & \textbf{0.0552}$^{*}$ & \textbf{0.0201}$^{*}$ & \textbf{0.0281}$^{*}$ & \textbf{0.0278}$^{*}$ & \textbf{0.0485}$^{*}$ & \textbf{0.0176}$^{*}$ & \textbf{0.0235}$^{*}$ & \textbf{0.0412}$^{*}$ & \textbf{0.0635}$^{*}$ & \textbf{0.0256}$^{*}$ & \textbf{0.0328}$^{*}$ & \textbf{0.0373}$^{*}$ & \textbf{0.0622}$^{*}$ & \textbf{0.0234}$^{*}$ & \textbf{0.0312}$^{*}$ \\
\midrule
\multirow{8}{*}{Tools}
& Frozen Tok.+GRM & 0.0201 & 0.0283 & 0.0103 & 0.0123 & 0.0188 & 0.0285 & 0.0102 & 0.0126 & 0.0146 & 0.0227 & 0.0080 & 0.0101 & 0.0128 & 0.0191 & 0.0069 & 0.0084 \\
& FT Tok. only & 0.0045 & 0.0067 & 0.0019 & 0.0025 & 0.0017 & 0.0054 & 0.0007 & 0.0017 & 0.0025 & 0.0050 & 0.0013 & 0.0019 & 0.0021 & 0.0034 & 0.0011 & 0.0014 \\
& FT GRM only & 0.0175 & 0.0330 & 0.0113 & 0.0163 & 0.0224 & 0.0312 & 0.0132 & 0.0160 & 0.0246 & 0.0322 & 0.0162 & 0.0187 & 0.0178 & 0.0310 & 0.0110 & 0.0152 \\
& FT Tok.+GRM & 0.0192 & 0.0347 & 0.0114 & 0.0164 & 0.0196 & 0.0315 & 0.0123 & 0.0162 & 0.0214 & 0.0372 & 0.0138 & 0.0188 & 0.0205 & 0.0317 & 0.0130 & 0.0166 \\
& FT Tok.+RT GRM & 0.0134 & 0.0231 & 0.0082 & 0.0113 & 0.0174 & 0.0291 & 0.0117 & 0.0155 & 0.0158 & 0.0230 & 0.0101 & 0.0125 & 0.0209 & 0.0312 & 0.0128 & 0.0161 \\
& Reformer & 0.0231 & 0.0360 & 0.0143 & 0.0184 & 0.0213 & 0.0317 & 0.0141 & 0.0175 & 0.0234 & 0.0354 & 0.0146 & 0.0186 & 0.0205 & 0.0314 & 0.0124 & 0.0158 \\
& DACT & \underline{0.0239} & \underline{0.0414} & \underline{0.0145} & \underline{0.0201} & \underline{0.0233} & \underline{0.0355} & \underline{0.0149} & \underline{0.0187} & \underline{0.0255} & \underline{0.0380} & \underline{0.0164} & \underline{0.0204} & \underline{0.0246} & \underline{0.0374} & \underline{0.0151} & \underline{0.0192} \\
& SCOPE-rank & \textbf{0.0248}$^{*}$ & \textbf{0.0428}$^{*}$ & \textbf{0.0152}$^{*}$ & \textbf{0.0212}$^{*}$ & \textbf{0.0244}$^{*}$ & \textbf{0.0373}$^{*}$ & \textbf{0.0155}$^{*}$ & \textbf{0.0199}$^{*}$ & \textbf{0.0265}$^{*}$ & \textbf{0.0397}$^{*}$ & \textbf{0.0173}$^{*}$ & \textbf{0.0218}$^{*}$ & \textbf{0.0256}$^{*}$ & \textbf{0.0392}$^{*}$ & \textbf{0.0159}$^{*}$ & \textbf{0.0206}$^{*}$ \\
\midrule
\multirow{8}{*}{Toys}
& Frozen Tok.+GRM & 0.0184 & 0.0303 & 0.0101 & 0.0132 & 0.0154 & 0.0229 & 0.0083 & 0.0102 & 0.0185 & 0.0278 & 0.0096 & 0.0119 & 0.0132 & 0.0250 & 0.0070 & 0.0100 \\
& FT Tok. only & 0.0059 & 0.0135 & 0.0025 & 0.0044 & 0.0048 & 0.0089 & 0.0025 & 0.0035 & 0.0055 & 0.0116 & 0.0024 & 0.0040 & 0.0075 & 0.0135 & 0.0029 & 0.0045 \\
& FT GRM only & 0.0159 & 0.0260 & 0.0103 & 0.0136 & 0.0152 & 0.0272 & 0.0092 & 0.0130 & 0.0282 & 0.0398 & 0.0176 & 0.0214 & 0.0235 & 0.0398 & 0.0154 & 0.0206 \\
& FT Tok.+GRM & 0.0176 & 0.0305 & 0.0117 & 0.0159 & 0.0192 & \underline{0.0326} & 0.0116 & \underline{0.0159} & 0.0284 & 0.0456 & 0.0185 & 0.0240 & 0.0262 & 0.0430 & 0.0169 & 0.0223 \\
& FT Tok.+RT GRM & 0.0176 & 0.0329 & 0.0120 & 0.0169 & 0.0159 & 0.0252 & 0.0100 & 0.0130 & 0.0196 & 0.0311 & 0.0116 & 0.0153 & 0.0248 & 0.0389 & 0.0160 & 0.0205 \\
& Reformer & 0.0188 & 0.0301 & 0.0127 & 0.0163 & 0.0176 & 0.0266 & 0.0110 & 0.0139 & 0.0240 & 0.0382 & 0.0154 & 0.0200 & 0.0232 & 0.0373 & 0.0156 & 0.0201 \\
& DACT & \underline{0.0208} & \underline{0.0353} & \underline{0.0140} & \underline{0.0186} & \underline{0.0200} & 0.0318 & \underline{0.0117} & 0.0155 & \underline{0.0309} & \underline{0.0523} & \underline{0.0197} & \underline{0.0267} & \underline{0.0269} & \underline{0.0455} & \underline{0.0179} & \underline{0.0239} \\
& SCOPE-rank & \textbf{0.0219}$^{*}$ & \textbf{0.0372}$^{*}$ & \textbf{0.0148}$^{*}$ & \textbf{0.0200}$^{*}$ & \textbf{0.0211}$^{*}$ & \textbf{0.0334}$^{*}$ & \textbf{0.0125}$^{*}$ & \textbf{0.0169}$^{*}$ & \textbf{0.0321}$^{*}$ & \textbf{0.0543}$^{*}$ & \textbf{0.0207}$^{*}$ & \textbf{0.0282}$^{*}$ & \textbf{0.0280}$^{*}$ & \textbf{0.0476}$^{*}$ & \textbf{0.0189}$^{*}$ & \textbf{0.0255}$^{*}$ \\
\bottomrule
\end{tabular}
}
\vskip -0.1in
\end{table*}

\textbf{Tokenizer updates must be coordinated with the recommender.}
Fine-tuning only the tokenizer performs poorly across datasets and periods. This confirms that changing item codes without adapting the generative recommender breaks the learned token-embedding alignment. In contrast, updating the recommender while keeping a stable tokenizer is more robust, but cannot fully track collaborative drift when the item-token interface becomes stale.

\textbf{Candidate evolution is useful but not automatically deployable.}
The drift-aware continual tokenizer consistently outperforms frozen-tokenizer and Reformer-style baselines in most periods, especially later periods where item semantics have accumulated more drift. This confirms that semantic evolution is valuable. The remaining question is whether every old-item code change produced by that evolution should be deployed. SCOPE answers this question at the interface level, selecting migrations that improve the ranking-stability frontier.

\textbf{SCOPE improves the deployment frontier.}
Across Beauty, Tools, and Toys, SCOPE-rank improves over full migration in all twelve dataset-period comparisons on H@10 and N@10, with average relative gains of 4.33\% and 5.74\%, respectively. These gains are consistent and non-trivial for a deployment-layer method that does not change the recommender architecture. The next subsection shows that the ranking improvement is obtained together with a much larger reduction in interface churn, which is the intended operating point of SCOPE: improving the accuracy--stability frontier rather than optimizing ranking accuracy alone.

\subsection{Accuracy--Stability Tradeoff}

Table~\ref{tab:stability_tradeoff} reports the Tools P1 stability study. Full migration is a strong ranking baseline, but it rewrites a large portion of the learned token interface: support-weighted churn reaches 28.6\%, head-item churn reaches 29.6\%, and average test-sequence perturbation reaches 25.3\%. Cost of continual tokenization is not merely the number of changed items; it is the amount of high-support supervision and serving history that must be reinterpreted after migration.

\textbf{Changing fewer IDs is not enough.}
Random-budget migration reduces the update count but hurts ranking, which shows that blind sparsification is not a valid solution. Support-low@15 strongly protects frequent items and achieves the lowest support churn, but its ranking quality is weaker than SCOPE-rank because it does not know whether a candidate migration improves top-$K$ recommendation. Drift-high is also insufficient: it follows semantic movement, but large code movement is not always ranking-useful.

\begin{table}[!t]
\centering
\caption{Tools P1 ranking--stability tradeoff (higher ranking and lower migration cost are better).}
\vskip -0.1in
\label{tab:stability_tradeoff}
\small
\setlength{\tabcolsep}{2.2pt}
\begin{tabular}{lccccc}
\toprule
\multirow{2}{*}{Method} & \multicolumn{2}{c}{Ranking} & \multicolumn{3}{c}{Migration} \\
\cmidrule(lr){2-3}\cmidrule(lr){4-6}
 & H@10 & N@10 & Support & Seq. & Head \\
\midrule
DACT & 0.0414 & 0.0201 & 0.286 & 0.253 & 0.296 \\
Drift-high & 0.0419 & 0.0206 & 0.245 & 0.216 & 0.228 \\
Random-budget & 0.0393 & 0.0191 & 0.240 & 0.215 & 0.207 \\
Support-low@15 & 0.0418 & 0.0205 & \textbf{0.040} & \textbf{0.106} & \textbf{0.000} \\
Support-low-20\% & 0.0415 & 0.0203 & 0.118 & 0.167 & 0.044 \\
SCOPE-drift & 0.0421 & 0.0206 & 0.120 & 0.167 & 0.046 \\
SCOPE-rank & \textbf{0.0428} & \textbf{0.0212} & 0.050 & 0.108 & \textbf{0.000} \\
\bottomrule
\end{tabular}
\vskip -0.1in
\end{table}

\begin{figure}[!t]
    \centering
    \includegraphics[width=\columnwidth]{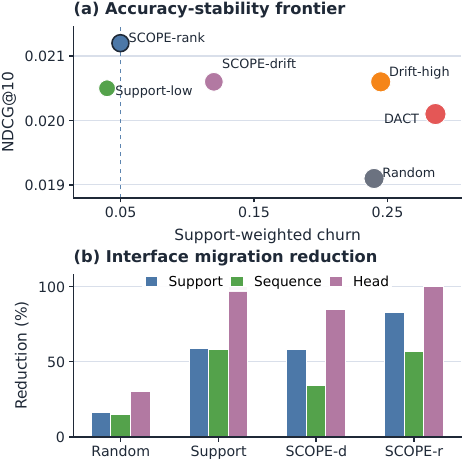}
    \vskip -0.1in
    \caption{Accuracy--stability frontier and migration reduction.}
    \label{fig:tradeoff_summary}
     \vskip -0.1in
\end{figure}

SCOPE improves the tradeoff by combining utility and interface cost. SCOPE-drift gives a balanced point with better H@10 than full migration and substantially lower support churn. SCOPE-rank gives the lowest-migration high-accuracy point: it achieves the best N@10 with only 4.96\% support-weighted churn. Figure~\ref{fig:tradeoff_summary} visualizes the frontier and migration reduction. SCOPE-rank is placed in the high-accuracy, low-churn region, while random and drift-only policies either lose accuracy or retain high churn.

SCOPE-rank reduces support-weighted churn by 82.7\%, sequence perturbation by 57.2\%, and eliminates head-item churn in the Tools P1 transition. This is the key deployment advantage: the recommender sees far fewer rewritten high-support token targets while retaining the ranking benefit of semantic adaptation.

\begin{table}[!t]
\centering
\caption{Tools P1 deployment diagnostics; time is normalized by SCOPE-rank.}
\vskip -0.1in
\label{tab:deployment_diagnostics}
\small
\setlength{\tabcolsep}{2.8pt}
\resizebox{\columnwidth}{!}{%
\begin{tabular}{lcccccc}
\toprule
Method & N@10 & Support & Utility & Select & GRM & Total \\
\midrule
SCOPE-drift & 0.0206 & 0.120 & 0.00$\times$ & 0.04$\times$ & 1.00$\times$ & 1.04$\times$ \\
Lagrangian-select & 0.0208 & 0.072 & 1.00$\times$ & 0.06$\times$ & 1.00$\times$ & 2.06$\times$ \\
SCOPE-rank & \textbf{0.0212} & 0.050 & 1.00$\times$ & 0.08$\times$ & 1.00$\times$ & 2.08$\times$ \\
DP upper bound & 0.0213 & \textbf{0.049} & 1.00$\times$ & 7.60$\times$ & 1.00$\times$ & 9.60$\times$ \\
\midrule
Greedy gap & \multicolumn{6}{c}{0.6\% utility gap to DP upper bound} \\
\bottomrule
\end{tabular}
}
\vskip -0.1in
\end{table}

\textbf{Deployment overhead and optimality.}
Table~\ref{tab:deployment_diagnostics} compares SCOPE-rank with cheaper and more expensive selection alternatives. The recommender update after deploying a codebook is shared across deployment policies, so the additional cost of SCOPE comes from utility scoring and constrained selection. SCOPE-drift has negligible scoring cost but is less accurate because code movement is only a proxy for ranking utility. Lagrangian-select uses the same utility scores but lacks explicit feasibility control, producing a weaker support frontier. The DP upper bound gives only a small utility improvement over greedy selection while requiring much higher selection time. This supports the use of the deterministic greedy selector in the main experiments: most SCOPE-specific offline cost comes from utility scoring, while the greedy selection step itself is small.

\begin{figure}[!t]
    \centering
    \includegraphics[width=0.9\columnwidth]{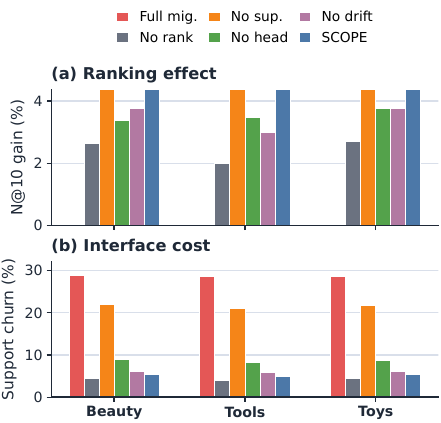}
    \vskip -0.1in
    \caption{Component analysis: N@10 gain over full migration and support-weighted churn.}
     \vskip -0.1in
    \label{fig:ablation_tradeoff}
\end{figure}

\subsection{Component Analysis}

Figure~\ref{fig:ablation_tradeoff} and Table~\ref{tab:ablation_study} study the major design choices on Beauty, Tools, and Toys. The figure separates the two quantities that matter for deployment: ranking gain over full migration and support-weighted churn. The comparison reveals complementary roles for utility estimation and stability constraints.

\textbf{Rank-aligned utility is needed for recommendation quality.}
Removing the rank utility produces the lowest support churn on all three datasets, because the selector becomes conservative toward frequent items. However, it loses ranking quality compared with SCOPE-rank. This confirms that support protection cannot identify which semantic-ID migrations are useful for retrieval.

\textbf{Support and head constraints are needed for deployability.}
Removing support cost achieves strong H@10, but its support-weighted churn increases sharply. Removing the head guard has a smaller ranking effect, yet it permits unnecessary updates among high-frequency items. These results explain why SCOPE does not optimize utility alone: a migration policy can look accurate offline while still rewriting too much of the serving interface.

\textbf{The full model gives the most balanced behavior.}
SCOPE-rank obtains the best N@10 on all three datasets while keeping support churn close to the most conservative variants. This balance is important in continual generative recommendation, where an offline accuracy gain can be unattractive if it rewrites a large fraction of high-traffic token targets.

\begin{table*}[!t]
\centering
\caption{Component analysis across datasets (higher ranking and lower support churn are better).}
\vskip -0.1in
\label{tab:ablation_study}
\small
\begin{tabular}{lccccccccc}
\toprule
\multirow{2}{*}{Variant} &
\multicolumn{3}{c}{Beauty} &
\multicolumn{3}{c}{Tools} &
\multicolumn{3}{c}{Toys} \\
\cmidrule(lr){2-4}\cmidrule(lr){5-7}\cmidrule(lr){8-10}
 & H@10 & N@10 & Support & H@10 & N@10 & Support & H@10 & N@10 & Support \\
\midrule
DACT & 0.0531 & 0.0266 & 0.288 & 0.0414 & 0.0201 & 0.286 & 0.0353 & 0.0186 & 0.287 \\
No rank utility & 0.0540 & 0.0273 & \textbf{0.044} & 0.0418 & 0.0205 & \textbf{0.040} & 0.0360 & 0.0191 & \textbf{0.045} \\
No support cost & \textbf{0.0561} & 0.0278 & 0.220 & \textbf{0.0432} & 0.0210 & 0.210 & \textbf{0.0376} & 0.0196 & 0.218 \\
No head guard & 0.0548 & 0.0275 & 0.090 & 0.0424 & 0.0208 & 0.083 & 0.0367 & 0.0193 & 0.088 \\
No drift term & 0.0545 & 0.0276 & 0.061 & 0.0422 & 0.0207 & 0.058 & 0.0366 & 0.0193 & 0.061 \\
SCOPE-rank & 0.0552 & \textbf{0.0281} & 0.053 & 0.0428 & \textbf{0.0212} & 0.050 & 0.0372 & \textbf{0.0200} & 0.053 \\
\bottomrule
\end{tabular}
\end{table*}

\subsection{Additional Diagnostics}

\textbf{Stability across successive updates.}
Table~\ref{tab:successive_updates} compares each policy's deployed codebooks across Tools P1--P4. SCOPE-rank improves N@10 at every update while reducing mean support churn from .274 to .052 (81.1\%) and sequence perturbation from .246 to .116 (52.9\%).

\begin{table}[!t]
\centering
\caption{Successive Tools updates between each policy's deployed codebooks; new items are excluded.}
\vskip -0.1in
\label{tab:successive_updates}
\small
\setlength{\tabcolsep}{3.2pt}
\begin{tabular}{clccc}
\toprule
Period & Policy & N@10 & $C_{\rm sup}$ & $C_{\rm seq}$ \\
\midrule
P1 & Full & .0201 & .286 & .253 \\
   & SCOPE-rank & \textbf{.0212} & \textbf{.050} & \textbf{.108} \\
P2 & Full & .0187 & .264 & .235 \\
   & SCOPE-rank & \textbf{.0199} & \textbf{.054} & \textbf{.124} \\
P3 & Full & .0204 & .277 & .255 \\
   & SCOPE-rank & \textbf{.0218} & \textbf{.045} & \textbf{.113} \\
P4 & Full & .0192 & .269 & .241 \\
   & SCOPE-rank & \textbf{.0206} & \textbf{.058} & \textbf{.118} \\
\midrule
Mean & Full & .0196 & .274 & .246 \\
     & SCOPE-rank & \textbf{.0209} & \textbf{.052} & \textbf{.116} \\
\bottomrule
\end{tabular}
\end{table}

\textbf{Collision-aware evaluation.}
The strict evaluator expands each generated SID to its bound items and evaluates the target's exact item rank. Table~\ref{tab:strict_collision} preserves SCOPE-rank's advantage over full migration. On 3,330 collision-free queries, SCOPE-rank obtains .0216 N@10 versus .0204; 88 collision-affected queries are audited separately.

\begin{table}[!t]
\centering
\caption{SID-level and strict item-level evaluation on Tools P1.}
\vskip -0.1in
\label{tab:strict_collision}
\small
\setlength{\tabcolsep}{3.2pt}
\begin{tabular}{llcc}
\toprule
Policy & Evaluator & H@10 & N@10 \\
\midrule
Full & SID level & .0414 & .0201 \\
Full & Strict item & .0412 & .0199 \\
SCOPE & SID level & \textbf{.0428} & \textbf{.0212} \\
SCOPE & Strict item & .0426 & .0211 \\
\bottomrule
\end{tabular}
\end{table}

Appendix~\ref{app:additional_experiments} provides candidate-generator and recommender-backbone generality, item-level utility calibration, matched-cost and component analyses, catalog/head provenance, collision diagnostics, and measured offline update work. Together, these tests show that SCOPE's ranking gains arise from the deployment decision and accompany consistently lower realized interface rewriting.

\subsection{Sensitivity Analysis}

\begin{figure}[!t]
    \centering
    \includegraphics[width=0.9\columnwidth]{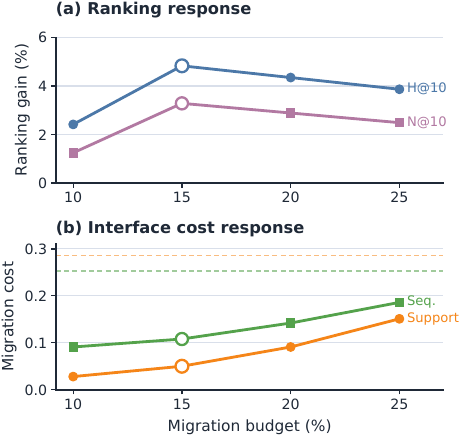}
    \vskip -0.1in
    \caption{Tools P1 budget sensitivity; dashed lines denote full migration.}
    \label{fig:sensitivity_budget}
     \vskip -0.2in
\end{figure}

We also analyze sensitivity to the migration budget and support constraint. Figure~\ref{fig:sensitivity_budget} shows a clear monotonic cost pattern: increasing the budget allows more migrations and therefore raises support churn and sequence perturbation. Ranking quality follows a different trend. A very small budget is stable but may reject useful migrations, while larger budgets introduce more interface changes without proportional accuracy gains. The 15\% setting offers the best operating point in this study, preserving ranking quality while keeping support-weighted and sequence-level perturbation low.

\section{Conclusion}
\label{sec:conclusion}

This paper argues that semantic IDs in generative recommendation should be treated as stable model-facing interfaces rather than disposable tokenizer outputs. We formulate continual semantic-ID adaptation as stability-constrained interface evolution and propose SCOPE, a deployment layer that selects ranking-useful migrations under explicit churn constraints. This formulation separates semantic discovery from interface deployment and exposes a utility-cost frontier that is hidden by ranking metrics alone. Across continual recommendation experiments, SCOPE reduces support-weighted and sequence-level migration cost while preserving or improving HR/NDCG. The broader implication is that future continual generative recommenders should report both ranking quality and interface migration, since a model that frequently rewrites high-support semantic IDs can be costly to maintain even when its offline accuracy is competitive.

\begin{acks}
This work was supported by the Hong Kong UGC General Research Fund no. 17203320 and 17209822, and the project grants from the HKU-SCF FinTech Academy.
\end{acks}

\balance
\bibliographystyle{ACM-Reference-Format}
\bibliography{reference}

@article{hidasi2015gru4rec,
  title={Session-based Recommendations with Recurrent Neural Networks},
  author={Hidasi, Bal{\'a}zs and Karatzoglou, Alexandros and Baltrunas, Linas and Tikk, Domonkos},
  journal={arXiv preprint arXiv:1511.06939},
  year={2015}
}

@inproceedings{kang2018sasrec,
  title={Self-Attentive Sequential Recommendation},
  author={Kang, Wang-Cheng and McAuley, Julian},
  booktitle={2018 IEEE International Conference on Data Mining},
  pages={197--206},
  year={2018},
  organization={IEEE}
}

@inproceedings{he2020lightgcn,
  title={LightGCN: Simplifying and Powering Graph Convolution Network for Recommendation},
  author={He, Xiangnan and Deng, Kuan and Wang, Xiang and Li, Yan and Zhang, Yongdong and Wang, Meng},
  booktitle={Proceedings of the 43rd International ACM SIGIR Conference on Research and Development in Information Retrieval},
  pages={639--648},
  year={2020}
}

@inproceedings{geng2022p5,
  title={Recommendation as Language Processing (RLP): A Unified Pretrain, Personalized Prompt and Predict Paradigm (P5)},
  author={Geng, Shijie and Liu, Shuchang and Fu, Zuohui and Ge, Yingqiang and Zhang, Yongfeng},
  booktitle={Proceedings of the 16th ACM Conference on Recommender Systems},
  pages={299--315},
  year={2022}
}

@article{wang2023generative,
  title={Generative Recommendation: Towards Next-generation Recommender Paradigm},
  author={Wang, Wenjie and Lin, Xinyu and Feng, Fuli and He, Xiangnan and Chua, Tat-Seng},
  journal={arXiv preprint arXiv:2304.03516},
  year={2023}
}

@article{li2024generative_survey,
  title={A Survey of Generative Search and Recommendation in the Era of Large Language Models},
  author={Li, Yongqi and Lin, Xinyu and Wang, Wenjie and Feng, Fuli and Pang, Liang and Li, Wenjie and Nie, Liqiang and He, Xiangnan and Chua, Tat-Seng},
  journal={arXiv preprint arXiv:2404.16924},
  year={2024}
}

@inproceedings{rajput2023tiger,
  title={Recommender Systems with Generative Retrieval},
  author={Rajput, Shashank and Mehta, Nikhil and Singh, Anima and Keshavan, Raghunandan Hulikal and Vu, Trung and Heldt, Lukasz and Hong, Lichan and Tay, Yi and Tran, Vinh Q. and Samost, Jonah and Kula, Maciej and Chi, Ed H. and Sathiamoorthy, Maheswaran},
  booktitle={Advances in Neural Information Processing Systems},
  volume={36},
  pages={10299--10315},
  year={2023}
}

@inproceedings{hua2023index,
  title={How to Index Item IDs for Recommendation Foundation Models},
  author={Hua, Wenyue and Xu, Shuyuan and Ge, Yingqiang and Zhang, Yongfeng},
  booktitle={Proceedings of the Annual International ACM SIGIR Conference on Research and Development in Information Retrieval in the Asia Pacific Region},
  pages={195--204},
  year={2023}
}

@inproceedings{zheng2024lcrec,
  title={Adapting Large Language Models by Integrating Collaborative Semantics for Recommendation},
  author={Zheng, Bowen and Hou, Yupeng and Lu, Hongyu and Chen, Yu and Zhao, Wayne Xin and Chen, Ming and Wen, Ji-Rong},
  booktitle={2024 IEEE 40th International Conference on Data Engineering},
  pages={1435--1448},
  year={2024},
  organization={IEEE}
}

@inproceedings{wang2024letter,
  title={Learnable Item Tokenization for Generative Recommendation},
  author={Wang, Wenjie and Bao, Honghui and Lin, Xinyu and Zhang, Jizhi and Li, Yongqi and Feng, Fuli and Ng, See-Kiong and Chua, Tat-Seng},
  booktitle={Proceedings of the 33rd ACM International Conference on Information and Knowledge Management},
  pages={2400--2409},
  year={2024}
}

@inproceedings{wang2024eager,
  title={EAGER: Two-Stream Generative Recommender with Behavior-Semantic Collaboration},
  author={Wang, Ye and Xun, Jiahao and Hong, Minjie and Zhu, Jieming and Jin, Tao and Lin, Wang and Li, Haoyuan and Li, Linjun and Xia, Yan and Zhao, Zhou and Dong, Zhenhua},
  booktitle={Proceedings of the 30th ACM SIGKDD Conference on Knowledge Discovery and Data Mining},
  pages={3245--3254},
  year={2024}
}

@inproceedings{wang2024colarec,
  title={Content-Based Collaborative Generation for Recommender Systems},
  author={Wang, Yidan and Ren, Zhaochun and Sun, Weiwei and Yang, Jiyuan and Liang, Zhixiang and Chen, Xin and Xie, Ruobing and Yan, Su and Zhang, Xu and Ren, Pengjie and Chen, Zhumin and Xin, Xin},
  booktitle={Proceedings of the 33rd ACM International Conference on Information and Knowledge Management},
  pages={2420--2430},
  year={2024}
}

@inproceedings{liu2025etegrec,
  title={Generative recommender with end-to-end learnable item tokenization},
  author={Liu, Enze and Zheng, Bowen and Ling, Cheng and Hu, Lantao and Li, Han and Zhao, Wayne Xin},
  booktitle={Proceedings of the 48th International ACM SIGIR Conference on Research and Development in Information Retrieval},
  pages={729--739},
  year={2025}
}

@article{zheng2025utgrec,
  title={Universal Item Tokenization for Transferable Generative Recommendation},
  author={Zheng, Bowen and Lu, Hongyu and Chen, Yu and Zhao, Wayne Xin and Wen, Ji-Rong},
  journal={arXiv preprint arXiv:2504.04405},
  year={2025}
}

@article{qu2025tokenrec,
  title={TokenRec: Learning to Tokenize ID for LLM-based Generative Recommendation},
  author={Qu, Haohao and Fan, Wenqi and Zhao, Zihuai and Li, Qing},
  journal={arXiv preprint arXiv:2406.10450},
  year={2024}
}

@article{xiao2025unger,
  title={PRORec: Prototypical Contrastive Learning for Generative Recommendation},
  author={Xiao, Longtao and Wang, Haozhao and Wang, Cheng and Ji, Linfei and Wang, Yifan and Zhu, Jieming and Dong, Zhenhua and Zhang, Rui and Li, Ruixuan},
  journal={arXiv preprint arXiv:2502.06269},
  year={2025}
}

@article{feng2026dact,
  title={Drift-Aware Continual Tokenization for Generative Recommendation},
  author={Feng, Yuebo and Liu, Jiahao and Han, Mingzhe and Li, Dongsheng and Gu, Hansu and Zhang, Peng and Lu, Tun and Gu, Ning},
  journal={arXiv preprint arXiv:2603.29705},
  year={2026}
}

@article{kirkpatrick2017ewc,
  title={Overcoming Catastrophic Forgetting in Neural Networks},
  author={Kirkpatrick, James and Pascanu, Razvan and Rabinowitz, Neil and Veness, Joel and Desjardins, Guillaume and Rusu, Andrei A. and Milan, Kieran and Quan, John and Ramalho, Tiago and Grabska-Barwinska, Agnieszka and Hassabis, Demis and Clopath, Claudia and Kumaran, Dharshan and Hadsell, Raia},
  journal={Proceedings of the National Academy of Sciences},
  volume={114},
  number={13},
  pages={3521--3526},
  year={2017}
}

@inproceedings{shin2017deep,
  title={Continual Learning with Deep Generative Replay},
  author={Shin, Hanul and Lee, Jung Kwon and Kim, Jaehong and Kim, Jiwon},
  booktitle={Advances in Neural Information Processing Systems},
  volume={30},
  year={2017}
}

@article{wang2024continual_survey,
  title={A Comprehensive Survey of Continual Learning: Theory, Method and Application},
  author={Wang, Liyuan and Zhang, Xingxing and Su, Hang and Zhu, Jun},
  journal={IEEE Transactions on Pattern Analysis and Machine Intelligence},
  volume={46},
  number={8},
  pages={5362--5383},
  year={2024}
}

@inproceedings{chen2023continual_retrieval,
  title={Continual Learning for Generative Retrieval over Dynamic Corpora},
  author={Chen, Jiangui and Zhang, Ruqing and Guo, Jiafeng and de Rijke, Maarten and Chen, Wei and Fan, Yixing and Cheng, Xueqi},
  booktitle={Proceedings of the 32nd ACM International Conference on Information and Knowledge Management},
  pages={306--315},
  year={2023}
}

@article{wu2021lifelong,
  title={Rethinking Lifelong Sequential Recommendation with Incremental Multi-Interest Attention},
  author={Wu, Yongji and Yin, Lu and Lian, Defu and Yin, Mingyang and Gong, Neil Zhenqiang and Zhou, Jingren and Yang, Hongxia},
  journal={arXiv preprint arXiv:2105.14060},
  year={2021}
}

@article{shi2024lsat,
  title={Preliminary Study on Incremental Learning for Large Language Model-based Recommender Systems},
  author={Shi, Tianhao and Zhang, Yang and Xu, Zhijian and Chen, Chong and Feng, Fuli and He, Xiangnan and Tian, Qi},
  journal={arXiv preprint arXiv:2312.15599},
  year={2023}
}

@article{yoo2025peso,
  title={Continual Low-Rank Adapters for LLM-based Generative Recommender Systems},
  author={Yoo, Hyunsik and Li, Ting-Wei and Kang, SeongKu and Liu, Zhining and Xu, Charlie and Qi, Qilin and Tong, Hanghang},
  journal={arXiv preprint arXiv:2510.25093},
  year={2025}
}

@inproceedings{oord2017vqvae,
  title={Neural Discrete Representation Learning},
  author={van den Oord, Aaron and Vinyals, Oriol and Kavukcuoglu, Koray},
  booktitle={Advances in Neural Information Processing Systems},
  volume={30},
  year={2017}
}

@article{bengio2013representation,
  title={Representation Learning: A Review and New Perspectives},
  author={Bengio, Yoshua and Courville, Aaron and Vincent, Pascal},
  journal={IEEE Transactions on Pattern Analysis and Machine Intelligence},
  volume={35},
  number={8},
  pages={1798--1828},
  year={2013}
}

@article{xu2025enhancing,
  title={Enhancing Robustness and Generalization Capability for Multimodal Recommender Systems via Sharpness-Aware Minimization},
  author={Xu, Jinfeng and Chen, Zheyu and Li, Jinze and Yang, Shuo and Wang, Wei and Hu, Xiping and Wong, Raymond Chi-Wing and Ngai, Edith C. H.},
  journal={IEEE Transactions on Knowledge and Data Engineering},
  volume={37}, number={11}, pages={6406--6419}, year={2025}
}

@inproceedings{xu2026vi,
  title={VI-MMRec: Similarity-Aware Training Cost-free Virtual User-Item Interactions for Multimodal Recommendation},
  author={Xu, Jinfeng and Chen, Zheyu and Yang, Shuo and Li, Jinze and Wan, Zitong and Wang, Hewei and Liu, Weijie and Li, Yijie and Ngai, Edith C. H.},
  booktitle={Proceedings of the 32nd ACM SIGKDD Conference on Knowledge Discovery and Data Mining V. 1},
  pages={1683--1692}, year={2026}
}

@article{xu2026dggvae,
  title={DGGVAE: Dual-Granularity Graph Variational Auto-Encoder for Group Recommendation},
  author={Xu, Jinfeng and Chen, Zheyu and Li, Jinze and Yang, Shuo and Wang, Wei and Wang, Hewei and Li, Yijie and Hu, Xiping and Ngai, Edith C. H.},
  journal={ACM Transactions on Information Systems},
  volume={44}, number={2}, pages={1--30}, year={2026}
}

@inproceedings{xu2026cammsr,
  title={CAMMSR: Category-Guided Attentive Mixture of Experts for Multimodal Sequential Recommendation},
  author={Xu, Jinfeng and Chen, Zheyu and Yang, Shuo and Li, Jinze and Wang, Hewei and Li, Yijie and Tang, Jianheng and Liu, Yunhuai and Ngai, Edith C. H.},
  booktitle={2026 IEEE 42nd International Conference on Data Engineering},
  pages={2206--2219}, year={2026}
}

@inproceedings{xu2026well,
  title={Well Begun is Half Done: Training-Free and Model-Agnostic Semantically Guaranteed User Representation Initialization for Multimodal Recommendation},
  author={Xu, Jinfeng and Chen, Zheyu and Yang, Shuo and Li, Jinze and Wang, Hewei and Tang, Jianheng and Wang, Wei and Hu, Xiping and Ngai, Edith C. H.},
  booktitle={Proceedings of the 49th International ACM SIGIR Conference on Research and Development in Information Retrieval},
  pages={2096--2106}, year={2026}
}

@article{xu2026one,
  title={One Graph, Multiple Gains: Single High-Quality Item-Item Graph for Multimodal Recommendation},
  author={Xu, Jinfeng and Chen, Zheyu and Peng, Ziyue and Yang, Shuo and Li, Jinze and Liu, Zewei and Li, Shujie and Du, Yipeng and Ngai, Edith C. H.},
  journal={arXiv preprint arXiv:2607.24607}, year={2026}
}

@article{xu2026neural,
  title={Neural Tree Collaborative Filtering: Rethinking Graph Collaborative Filtering as Tree Collaborative Filtering with Curvature-Aware Propagation Depth},
  author={Xu, Jinfeng and Chen, Zheyu and Peng, Ziyue and Yang, Shuo and Li, Jinze and Yuan, Wenhao and Chen, Jian and Ngai, Edith C. H.},
  journal={arXiv preprint arXiv:2608.10297}, year={2026}
}

@article{xu2026reflection,
  title={Reflection Is Not Always Worth It: Budgeted Reflection Allocation for Recommendation Agents},
  author={Xu, Jinfeng and Chen, Zheyu and Peng, Ziyue and Tang, Jianheng and Lin, Zheng and Yuan, Wenhao and Chen, Jian and Li, Shujie and Leung, Victor C. M.},
  journal={arXiv preprint arXiv:2611.19847}, year={2026}
}

@inproceedings{baikalov2026mitigating,
  title={Mitigating Collaborative Semantic ID Staleness in Generative Retrieval},
  author={Baikalov, Vladimir and Bagautdinov, Iskander and Muravyov, Sergey},
  booktitle={Proceedings of the 49th International ACM SIGIR Conference on Research and Development in Information Retrieval},
  pages={3602--3608}, year={2026}, doi={10.1145/3805712.3809877}
}

@inproceedings{zheng2025stability,
  title={Enhancing Embedding Representation Stability in Recommendation Systems with Semantic ID},
  author={Zheng, Carolina and Huang, Minhui and Pedchenko, Dmitrii and Rangadurai, Kaushik and Wang, Siyu and Nahum, Gaby and Lei, Jie and Yang, Yang and Liu, Tao and Luo, Zutian and Wei, Xiaohan and Ramasamy, Dinesh and Yang, Jiyan and Han, Yiping and Yang, Lin and Xu, Hangjun and Jin, Rong and Yang, Shuang},
  booktitle={Proceedings of the Nineteenth ACM Conference on Recommender Systems},
  pages={954--957}, year={2025}
}

\clearpage
\appendix

\section{Appendix}
\label{sec:appendix}
\renewcommand{\arraystretch}{1.0}
\subsection{Proofs}
\label{app:proofs}

\subsubsection{Proof of Theorem~\ref{thm:interface_bound}}

For a $T$-item history $h$, let $h^{(0)}$ use the deployed codebook and $h^{(j)}$ replace the first $j$ of $m$ rewritten positions. Let $\bar\ell_k(h)$ aggregate the semantic-ID-token losses of item position $k$. Uniformly over intermediate histories, one replacement affects at most $H$ subsequent item-position losses by at most $\rho$, so
\begin{equation}
 \frac{1}{T}\sum_{k=1}^{T}
 \left|\bar\ell_k(h^{(j)})-\bar\ell_k(h^{(j-1)})\right|
 \le \frac{H\rho}{T}.
\end{equation}
Applying the triangle inequality over the $m$ sequential replacements gives
\begin{equation}
 \Delta L_{\mathrm{seq}}(h)
 =\frac{1}{T}\sum_{k=1}^{T}
 \left|\bar\ell_k(h^{(m)})-\bar\ell_k(h^{(0)})\right|
 \le H\rho\frac{m}{T}
 =H\rho\Delta_{\mathrm{seq}}(h).
\end{equation}
Position-local influence gives $H=1$. Averaging over evaluation histories yields $\Delta L_{\mathrm{seq}}(\mathbf{x})\le H\rho\Delta_{\mathrm{seq}}(\mathbf{x})$.

For an old item $i$, the deployed ID changes if and only if $x_i=1$ and $c_i^t\neq \tilde c_i^{t+1}$. If $q_i$ is its frequency among evaluation-history positions,
\begin{equation}
\Delta_{\mathrm{seq}}(\mathbf{x})
=\sum_{i\in\mathcal{I}_{old}}q_i x_i\mathbf{1}[c_i^t\neq \tilde{c}_i^{t+1}].
\end{equation}
When $q_i=p_i$, this is $C_{\mathrm{sup}}(\mathbf{x})$. In general,
\begin{align}
|\Delta_{\mathrm{seq}}(\mathbf{x})-C_{\mathrm{sup}}(\mathbf{x})|
&=
\left|\sum_i(q_i-p_i)x_i\mathbf{1}[c_i^t\neq \tilde{c}_i^{t+1}]\right| \\
&\le
\sum_i |q_i-p_i|x_i\mathbf{1}[c_i^t\neq \tilde{c}_i^{t+1}] \\
&\le \sum_i |q_i-p_i|
= \|q-p\|_1.
\end{align}

Thus $\Delta_{\mathrm{seq}}(\mathbf{x})\le C_{\mathrm{sup}}(\mathbf{x})+\|q-p\|_1$ and
\begin{equation}
    \Delta L_{\mathrm{seq}}(\mathbf{x})
    \le H\rho\left(C_{\mathrm{sup}}(\mathbf{x})+\|q-p\|_1\right).
\end{equation}

\subsubsection{Proof of Proposition~\ref{prop:utility_robustness}}

Let $\hat{U}(S)=\sum_{i\in S}\hat{u}_i$ and $U^\star(S)=\sum_{i\in S}u_i^\star$. Since $|\hat{u}_i-u_i^\star|\le\epsilon$ and $|S|\le B$, any feasible set $S$ satisfies
\begin{equation}
    U^\star(S)-\epsilon B \le \hat{U}(S) \le U^\star(S)+\epsilon B.
\end{equation}

The $\gamma$-approximation condition gives
\begin{equation}
    \hat{U}(\hat{S})\ge \gamma \hat{U}(S_{\hat{U}}^\star),
\end{equation}
where $S_{\hat{U}}^\star$ optimizes $\hat U$ over feasible sets. Since $S^\star$ is feasible, $\hat{U}(S_{\hat{U}}^\star)\ge \hat{U}(S^\star)$, hence
\begin{align}
U^\star(\hat{S})
&\ge \hat{U}(\hat{S})-\epsilon B \ge \gamma\hat{U}(S^\star)-\epsilon B \\
&\ge \gamma(U^\star(S^\star)-\epsilon B)-\epsilon B = \gamma U^\star(S^\star)-(1+\gamma)\epsilon B.
\end{align}

\subsection{Additional Experiments}
\label{app:additional_experiments}

\begin{table}[!t]
\centering
\caption{Candidate-code generator generality on Tools P1.}
\vskip -0.1in
\label{tab:backbone_llm_comparison}
\small
\setlength{\tabcolsep}{3.0pt}
\begin{tabular}{llccc}
\toprule
Generator & Policy & H@10 & N@10 & Support \\
\midrule
\multirow{2}{*}{RQ-VAE/TIGER}
& Full migration & 0.0414 & 0.0201 & 0.286 \\
& SCOPE-rank & \textbf{0.0428} & \textbf{0.0212} & \textbf{0.050} \\
\midrule
\multirow{2}{*}{Llama-3.1 init.}
& Full migration & 0.0418 & 0.0202 & 0.274 \\
& SCOPE-rank & \textbf{0.0431} & \textbf{0.0213} & \textbf{0.055} \\
\midrule
\multirow{2}{*}{Qwen2.5 init.}
& Full migration & 0.0416 & 0.0202 & 0.279 \\
& SCOPE-rank & \textbf{0.0429} & \textbf{0.0212} & \textbf{0.052} \\
\midrule
\multirow{2}{*}{LC-Rec-style}
& Full migration & 0.0410 & 0.0199 & 0.262 \\
& SCOPE-rank & \textbf{0.0422} & \textbf{0.0208} & \textbf{0.061} \\
\bottomrule
\end{tabular}
\end{table}

\begin{table}[!t]
\centering
\caption{Downstream-recommender averages on Tools P1--P4.}
\vskip -0.1in
\label{tab:downstream_backbones}
\small
\setlength{\tabcolsep}{2.5pt}
\begin{tabular}{llcccc}
\toprule
Backbone & Policy & H@5 & H@10 & N@5 & N@10 \\
\midrule
TIGER & Full & .0243 & .0381 & .0152 & .0196 \\
      & SCOPE & \textbf{.0253} & \textbf{.0398} & \textbf{.0160} & \textbf{.0209} \\
LC-Rec & Full & .0218 & .0345 & .0137 & .0176 \\
       & SCOPE & \textbf{.0231} & \textbf{.0364} & \textbf{.0146} & \textbf{.0187} \\
HSTU & Full & .0258 & .0403 & .0161 & .0207 \\
     & SCOPE & \textbf{.0272} & \textbf{.0424} & \textbf{.0170} & \textbf{.0218} \\
\bottomrule
\end{tabular}
\end{table}

\begin{table}[!t]
\centering
\caption{Tools P1 utility and shortlist diagnostics.}
\vskip -0.1in
\label{tab:review_diagnostics}
\small
\setlength{\tabcolsep}{2.4pt}
\resizebox{\columnwidth}{!}{%
\begin{tabular}{llcccc}
\toprule
Diagnostic & Setting & Corr. & N@10 & Support & Time \\
\midrule
\multirow{4}{*}{Shortlist}
& 50 & 0.53 & 0.0206 & 0.052 & 0.42$\times$ \\
& 100 & 0.61 & 0.0209 & 0.051 & 0.68$\times$ \\
& 200 & \textbf{0.66} & \textbf{0.0212} & 0.050 & 1.00$\times$ \\
& 500 & 0.67 & \textbf{0.0212} & 0.050 & 2.35$\times$ \\
\midrule
\multirow{3}{*}{Head threshold}
& Top 1\% & -- & 0.0208 & \textbf{0.042} & 1.00$\times$ \\
& Top 5\% & -- & \textbf{0.0212} & 0.050 & 1.00$\times$ \\
& Top 10\% & -- & 0.0210 & 0.057 & 1.00$\times$ \\
\midrule
\multirow{2}{*}{Interaction}
& One-shot & -- & 0.0212 & \textbf{0.050} & 1.00$\times$ \\
& Batch re-score & -- & \textbf{0.0213} & 0.051 & 1.92$\times$ \\
\bottomrule
\end{tabular}
}
\end{table}

\begin{table}[!t]
\centering
\caption{Item-level utility calibration after joint updates (95\% item-bootstrap CIs).}
\vskip -0.1in
\label{tab:utility_calibration}
\small
\setlength{\tabcolsep}{3.2pt}
\begin{tabular}{lccc}
\toprule
Period & Spearman $\rho$ & 95\% CI & Top--bottom gain \\
\midrule
P1 & .66 & [.62,.69] & .0004 \\
P2 & .63 & [.59,.67] & .0005 \\
P3 & .61 & [.56,.65] & .0005 \\
P4 & .58 & [.53,.63] & .0006 \\
\bottomrule
\end{tabular}
\end{table}

\begin{table}[!t]
\centering
\caption{Tools P1 at matched support cost .050; N@10 is mean$\pm$std.}
\vskip -0.1in
\label{tab:matched_cost}
\small
\setlength{\tabcolsep}{2.0pt}
\begin{tabular}{lccccc}
\toprule
Policy & Cost & H@10 & N@10 & $C_{\rm seq}$ & $C_{\rm head}$ \\
\midrule
Random & .051 & .0402 & .0195$\pm$.0005 & .148 & .028 \\
Drift & .049 & .0415 & .0203$\pm$.0003 & .132 & .015 \\
Support & .050 & .0419 & .0207$\pm$.0002 & .114 & \textbf{.000} \\
SCOPE-rank & .050 & \textbf{.0428} & \textbf{.0212$\pm$.0002} & \textbf{.108} & \textbf{.000} \\
\bottomrule
\end{tabular}
\end{table}

\begin{table}[!t]
\centering
\caption{Utility and constraint decomposition on Tools P1.}
\vskip -0.1in
\label{tab:component_decomposition}
\small
\setlength{\tabcolsep}{2.0pt}
\begin{tabular}{lccccc}
\toprule
Policy & H@10 & N@10 & $C_{\rm sup}$ & $C_{\rm seq}$ & $C_{\rm head}$ \\
\midrule
Full migration & .0414 & .0201$\pm$.0002 & .286 & .253 & .296 \\
Utility only & \textbf{.0431} & .0210$\pm$.0003 & .212 & .186 & .163 \\
Constraints only & .0417 & .0205$\pm$.0002 & \textbf{.039} & \textbf{.105} & \textbf{.000} \\
Full SCOPE & .0428 & \textbf{.0212$\pm$.0002} & .050 & .108 & \textbf{.000} \\
\bottomrule
\end{tabular}
\end{table}

\subsubsection{Generality Across Candidate Generators and Recommenders}

With a fixed migration protocol, Table~\ref{tab:backbone_llm_comparison} shows higher H@10/N@10 and lower support churn for RQ-VAE/TIGER, Llama-3.1, Qwen2.5, and LC-Rec-style candidates. Across P1--P4, Table~\ref{tab:downstream_backbones} shows N@10 gains over full migration of 6.63\%, 6.25\%, and 5.31\% for TIGER, LC-Rec, and HSTU. SCOPE's deployment decision therefore complements both code discovery and recommender architecture.

\subsubsection{Utility Calibration and Selector Components}

Using the released implementation, reported seed, and an NVIDIA RTX PRO 6000, Table~\ref{tab:review_diagnostics} reruns shortlist sizes 50/100/200/500 with the candidate-minus-deployed rank term $\Delta r_i$ in Eq.~\eqref{eq:rank_utility}. Eq.~\eqref{eq:utility} adds drift and support. Correlation saturates near 200, while batch re-scoring adds .0001 N@10 at 1.91--1.95$\times$ the time. Candidate-item correlations after joint updating remain positive across P1--P4 (Table~\ref{tab:utility_calibration}). On P1, 1,875 positive-utility candidates average +.0019 realized $\Delta$N@10 with a 76\% positive-gain rate, whereas 139 non-positive candidates average $-.0008$ with an 8\% rate. Positive-pool gain rises from .0002 to .0035 across utility deciles.

At target support costs .04/.05/.08/.12, SCOPE-rank improves N@10 over the strongest baseline by 1.95\%/2.42\%/4.85\%/4.78\% (Table~\ref{tab:matched_cost}). Its descriptive interpolated AUC over [.041,.118] is .02153 versus .02058 for Drift-high. Table~\ref{tab:component_decomposition} separates the roles of utility in ranking and constraints in support, sequence, and head exposure.

\subsubsection{Catalog Evolution and Head Provenance}

At P1, SCOPE-rank support churn is .288/.053 on Beauty, .286/.050 on Tools, and .287/.053 on Toys, with higher SCOPE-rank N@10 throughout. Table~\ref{tab:catalog_accounting} accounts for 8,542 initial Tools items plus 420/415/420/420 arrivals (10,217 total). Table~\ref{tab:head_turnover} recomputes head sets from training support accumulated through each source period. Validation/test interactions are excluded.

\subsubsection{Exposure Mismatch and Collision Diagnostics}

Table~\ref{tab:pq_mismatch} reports the theorem's training-support/evaluation-exposure mismatch $\|p-q\|_1$. Across 24 codebooks (one full migration, three SCOPE budgets, and four random budgets with five seeds), support churn tracks held-out interaction churn, affected-record rate, and rewritten SID scalars with Spearman .929/.929/.935 and descriptive 95\% codebook-bootstrap intervals [.800,.981], [.810,.976], and [.813,.984] from 5,000 draws.

On Tools P1, a collision-penalized selector lowers catalog/query collision rates from 2.16\%/2.42\% to 1.05\%/.64\% while retaining .0210 N@10 (Table~\ref{tab:collision_diagnostics}).

\subsubsection{Measured Offline Update Work}

In the reference update harness, SCOPE-rank rewrites 69.8\% fewer old-item interaction positions and reduces measured retokenization/index-update time by 29.9\%/26.1\% (Table~\ref{tab:deployment_replay}). Fixed code length and vocabulary leave trie rebuild and prefix lookup unchanged.

Measured 1$\times$/10$\times$/100$\times$/1000$\times$ stress tests use disjoint replica offsets (Table~\ref{tab:deployment_scaling}). The 1000$\times$ harness contains 8.357M interactions, 56.534M old-item positions, and 9.885M uniquely keyed catalog rows. Over 30 warm materialization and 10 transactional SQLite repetitions, SCOPE-rank lowers p50 time by 64.8\%/30.0\%, while materialization/upsert p95 is 15.592/1546.206 ms versus 41.706/2218.766 ms for full migration.

\begin{table}[!t]
\centering
\caption{Tools catalog accounting; assigned SIDs are distinct new-item sequences.}
\vskip -0.1in
\label{tab:catalog_accounting}
\small
\setlength{\tabcolsep}{2.2pt}
\begin{tabular}{@{}lrrrr@{}}
\toprule
Quantity & P0$\rightarrow$P1 & P1$\rightarrow$P2 & P2$\rightarrow$P3 & P3$\rightarrow$P4 \\
\midrule
Old items & 8,542 & 8,962 & 9,377 & 9,797 \\
New items & 420 & 415 & 420 & 420 \\
Assigned SIDs & 405 & 401 & 403 & 404 \\
Changed candidates & 2,014 & 1,850 & 1,720 & 1,650 \\
Selected migrations & 1,238 & 1,140 & 1,050 & 1,010 \\
Selected/changed & 61.5\% & 61.6\% & 61.0\% & 61.2\% \\
\bottomrule
\end{tabular}
\end{table}

\begin{table}[!t]
\centering
\caption{Dynamic Tools head sets and source-period training support.}
\vskip -0.1in
\label{tab:head_turnover}
\small
\setlength{\tabcolsep}{2.6pt}
\begin{tabular}{lrrrrr}
\toprule
Source periods & $|\mathcal H_t|$ & $|\mathcal H_{t+1}|$ & Inter. & Jaccard & Mass \\
\midrule
P0$\rightarrow$P1 & 427 & 448 & 380 & .768 & 42.5\% \\
P1$\rightarrow$P2 & 448 & 469 & 395 & .757 & 43.1\% \\
P2$\rightarrow$P3 & 469 & 490 & 410 & .747 & 43.8\% \\
\bottomrule
\end{tabular}
\end{table}

\begin{table}[!t]
\centering
\caption{Mismatch between training support $p$ and evaluation exposure $q$.}
\vskip -0.1in
\label{tab:pq_mismatch}
\small
\setlength{\tabcolsep}{5pt}
\begin{tabular}{lcccc}
\toprule
Dataset & P1 & P2 & P3 & P4 \\
\midrule
Beauty & 0.118 & 0.127 & 0.136 & 0.141 \\
Tools & 0.104 & 0.112 & 0.119 & 0.126 \\
Toys & 0.121 & 0.130 & 0.139 & 0.145 \\
\bottomrule
\end{tabular}
\end{table}

\begin{table}[!t]
\centering
\caption{Tools P1 collision diagnostics; group size excludes singleton SIDs.}
\vskip -0.1in
\label{tab:collision_diagnostics}
\small
\setlength{\tabcolsep}{4pt}
\begin{tabular}{lccc}
\toprule
Policy & Collision & Group size & N@10 \\
\midrule
Full migration & 2.31\% & 2.18 & 0.0201 \\
Random-budget & 2.27\% & 2.15 & 0.0191 \\
Support-low@15 & 2.19\% & 2.12 & 0.0205 \\
SCOPE-rank & \textbf{2.16\%} & \textbf{2.10} & \textbf{0.0212} \\
\bottomrule
\end{tabular}
\end{table}

\begin{table}[!t]
\centering
\caption{Tools P1 reference-harness update work (100 warm repetitions; ms).}
\vskip -0.1in
\label{tab:deployment_replay}
\small
\setlength{\tabcolsep}{2.5pt}
\resizebox{\columnwidth}{!}{%
\begin{tabular}{lrrrrr}
\toprule
Policy & Changed & Rewritten pos. & Retoken. & Index & Cache \\
\midrule
Full & 2,014 & 21,970 & 2.635 & 3.287 & 6.700 \\
SCOPE & 1,238 & 6,632 & 1.848 & 2.430 & 4.130 \\
Reduction & 38.5\% & 69.8\% & 29.9\% & 26.1\% & 38.4\% \\
\bottomrule
\end{tabular}}
\end{table}

\begin{table}[!t]
\centering
\caption{Measured p50 time by workload scale (Full/SCOPE-rank; $B=1500$, $C_{\rm sup}=.044$).}
\vskip -0.1in
\label{tab:deployment_scaling}
\small
\setlength{\tabcolsep}{3.0pt}
\begin{tabular}{rcc}
\toprule
Scale & SID materialization (ms) & SQLite upsert (ms) \\
\midrule
1$\times$ & .010/.004 & 1.752/1.204 \\
10$\times$ & .278/.093 & 18.876/13.328 \\
100$\times$ & 2.544/1.071 & 201.136/138.090 \\
1000$\times$ & 40.877/14.369 & 2175.597/1522.930 \\
\bottomrule
\end{tabular}
\end{table}

\clearpage

\end{document}